\documentclass[letter]{aa}

\usepackage{txfonts}
\usepackage{lipsum}
\usepackage{subcaption}         
                               
\usepackage{lscape}             
\usepackage{placeins}          
\usepackage{graphicx,upgreek}
\usepackage{booktabs}
\usepackage{xcolor}
\definecolor{lightblue}{RGB}{217,234,247}
\definecolor{lightorange}{RGB}{248,220,197}

\newcommand{\kB}{\ensuremath{k_{\textnormal{B}}}\xspace}
\newcommand{\Hm}{H$^{-}$\,}
\newcommand{\Ht}{$\rm H_2$\,}
\newcommand{\Hh}{H$_{2}^{-}$\,}

 \usepackage{hyperref}
\hypersetup{
  colorlinks=true,
  linkcolor=blue,
  citecolor=blue,
  filecolor=magenta,      
  urlcolor=blue,
}

\usepackage{pdfcomment}

\begin{document}

\title{Minimum radio signal  in circumplanetary discs from the molecular plasma continuum}

   \subtitle{}

   \titlerunning{Molecular plasma continuum in CPDs}
   
   \authorrunning{Dom\'inguez-Jamett et al.}

   \author{Oriana~Dom\'inguez-Jamett\inst{\ref{UCH},\ref{CAM}}
          ,
          Simon~Casassus\inst{\ref{UCH}}
          ,
          Hening Wu\inst{\ref{NEV}}
          \and
          Zhaohuan Zhu\inst{\ref{NEV}}
        }

   \institute{Departamento de Astronom\'{\i}a, Universidad de Chile, Camino El Observatorio 1515, Las Condes, Santiago, Chile
     \label{UCH}
     \and
     {Institute of Astronomy, University of Cambridge, Madingley Rd, CB30HA, Cambridge, UK \email{osd23@cam.ac.uk} \label{CAM}}
     \and
   Department of Physics and Astronomy, University of Nevada, Las Vegas, 4505 S. Maryland Parkway, Las Vegas, NV 89154, USA \label{NEV} }
   \date{Received 21/10/2026; accepted 24/11/2026}

  \abstract
  {The sub-millimetre opacity in the putative circumplanetary discs (CPDs) around accreting thermal-mass bodies is assumed to be dominated by the dust continuum. However, the delivery of solids to the CPD is uncertain, as  larger  grains  are filtered out of the planetary gap. Residual ionisation of the atomic and molecular medium leads to \Hm and \Hh continuum radiation. At sub-mm wavelengths, such  ``molecular plasma'' radiation may be  comparable to the  dust continuum, especially in dust-deprived CPDs.}
  {We revisit the multi-frequency observations of protoplanet PDS~70c with a focus on molecular plasma radiation, and extend this CPD model to estimate observability limits for generic dust-deprived CPDs.}  
  {The CPD model is  a steady-state magnetised viscous accretion disc. Gibbs free energy equilibrium determines fractional H and \Ht abundances and metal ionisation fractions.   The model is calibrated with the observed spectral energy distribution (SED) of PDS~70c  before simulating  generic  1 and 10~$M_{\rm Jup}$ protoplanets with dusty and  dust-deprived CPDs.}
  {The inclusion of \Hh free-free emission reproduces the SED of PDS~70c, including the turnover in ALMA Band~9,  with a  dust-to-gas mass ratio upper limit of $\log(\zeta) < -6.0$. For generic CPDs, we find that the radio luminosity  of dust-free discs is independent of the stellar orbital radius, and is dominated by  the inner   regions of the CPDs. Dust-free magnetised discs  around 1 and 10~$M_{\rm Jup}$ planets should be detectable by ALMA down to accretion rates of $10^{-6}~M_{\rm Jup}~\rm yr^{-1}$ and $10^{-6.8}~M_{\rm Jup}~\rm yr^{-1}$, respectively, corresponding to emitting regions with a radius of $R_{\rm max} \approx  0.04\,$au. The widespread non-detection of sub-mm CPDs therefore places constraints on planetary accretion rates, which regulate the size of the optically thick emitting region and the total continuum flux.}
  {}


   \maketitle
   \nolinenumbers

\section{Introduction}\label{sec:introduction}
The main source of sub-mm opacity in the circumplanetary environment
is generally assumed to stem from the vibrational modes of dust grains
\citep[e.g.][]{Zhu2018MNRAS.479.1850Z,
  Shibaike2026ApJ..1006L..26S}. However, in the case of thermal-mass
bodies, the gas-to-dust ratio in circumplanetary discs (CPDs) is very
uncertain because of dust filtering \citep[e.g.][their Sec. 3.7]{Dominguez2025A&A...702A..18D}.  Under specific
circumstances, and especially in dust-deprived systems, other emission
mechanisms may be significant.

Analytical models of circumplanetary discs (CPDs) predict gas temperatures of $T \sim 2000$\,K \citep[e.g.][]{Hasegawa2021ApJ...923...27H}. At such temperatures  the collisional ionisation of metals results in residual ionisation fractions. Encounters between  free electrons and atomic or molecular hydrogen form the negative hydrogen ion \Hm and the negative  molecular hydrogen ion \Hh. The negative hydrogen ion \Hm is the dominant source of opacity at the optical/IR in the Sun and cooler stars \citep{Wildt1939ApJ....90..611W}, while the negative hydrogen molecular ion \Hh becomes important in M and cooler stars \citep{Somerville1964ApJ...139..192S}. We refer to the free-free continua of \Hm and \Hh as ``molecular plasma'' radiation. 

In this Letter, we extend the CPD model of \citet[hereafter DJ25]{Dominguez2025A&A...702A..18D} to include molecular plasma opacity (Sec.~\ref{sec:methodology}). We apply it to PDS~70c, and  assess the radio-observability of generic CPDs (Sec.~\ref{sec:results}), before  summarising our conclusions  (Sec.~\ref{sec:conclusion}).

\section{Methodology} \label{sec:methodology}
The contribution of the \Hm and/or \Hh continua from the circumplanetary environment can be quantified with an analytical CPD model, with  prescribed temperature and mass density profiles (Appendix~\ref{sec:cpd_profile}). As in  DJ25, we implement the magnetised disc model from \citet{Hasegawa2021ApJ...923...27H}, with a variable viscosity parameter $\alpha(R)$ that depends on the accretion rate $\dot{M}_{\rm p}$ and the planetary surface magnetic field strength $B_{\rm ps}$.  Dust contribution is included via the dust-to-gas ratio ($\zeta$) values.

\subsection{Updates in the parametric magnetised disc} \label{sec:new_model}

The magnetised disc model in DJ25, calculated abundances of ionised metals, free electrons, and \Hm, but neglected molecular hydrogen (\Ht), which becomes the dominant state of hydrogen in cooler gas regions \citep[where $T\lesssim 3000$~K,][]{Heng2017eatc.book.....H}. We recalculated species abundances incorporating $\rm H \leftrightarrow H_2$ chemical equilibrium (Appendix~\ref{sec:abundance_H2} for the full derivation) and included \Ht in subsequent steps (Appendix~\ref{sec:ionisation_frac}).

Flux densities include  free-free and bound-free gas opacities as well as  thermal dust emission. For the ionised gas emission, we maintained the free-free contribution from metals followed by DJ25, but changed the free-free and bound-free opacities of \Hm given by \cite{Gray2022oasp.book.....G} to the ones given by \cite{John1988A&A...193..189J}, whose extrapolations behave well even for $\lambda \gg 10\, \rm \mu m$.

Here we included  free-free absorption from \Hh,
\begin{equation}
  \rm{H_2+ e}+h \nu \rightarrow \rm{H_2+ e},
  \label{eq:total_tau}
\end{equation}
following the opacity from \citet{John1994MNRAS.269..865J}, which agrees with \citet[][their Table~1]{Bell1980JPhB...13.1859B} at longer wavelengths. Bound-free \Hh emission is negligible \citep{Somerville1964ApJ...139..192S}. At long wavelengths, molecular line opacities drop while \Hm and \Hh continua increase, making molecular plasma continua the dominant gas opacity \citep[][their Fig.~1]{Freedman2014ApJS..214...25F}.

For the thermal dust emission, assuming well-mixed dust and gas, the optical depth is
\begin{equation}
  \tau_{\rm dust}(z) = \int_{z}^{\infty} \rho(z) \kappa_{\rm mm} dz,
  \label{eq:tau-dust}
\end{equation}
where $\rho(z)$ is the mass density of the gas and $\kappa_{\rm mm}$ is the opacity given by $\kappa_{\rm mm}=3.4 \zeta \times \frac{0.87 \rm mm}{\lambda}  \, {\rm cm}^{2}/ {\rm g}$  \citep[][with the dust-to-gas ratio set as $\zeta$=0.01]{Andrews2012ApJ...744..162A}. This optical depth informs on the dust continuum contribution to the emergent CPD luminosity, constraining the dust-to-gas ratio (see Appendix~\ref{sec:cpd_model}).

The total optical depth is the sum of all contributions
$  \tau_{\nu}^{\rm tot}=\tau_{\nu}^{\rm metals}+\tau_{\nu}^{{{\rm H}^{-}}_{\rm ff}}+\tau_{\nu}^{{{\rm H}^{-}}_{\rm bf}}+\tau_{\nu}^{{{\rm H_2}^{-}}_{\rm ff}}+\tau_{\nu}^{\rm dust}.
  \label{eq:total_tau}$ With the total emergent flux 
\begin{equation}
  F_{\nu}=\int_{R_{\rm in}}^{R_{\rm out}} \underbrace{\int_{0}^{\tau_{\nu}^{\rm tot}} e^{-(\tau_{\nu}^{\rm tot}-\tau_{\nu}')} B_{\nu}(\tau_{\nu}') d \tau_{\nu}'}_{I_{\nu}(R)} ~ \frac{ 2 \pi R}{d^{2}} dR,
  \label{eq:F_tot}
\end{equation}
where  $B_{\nu}(\tau_{\nu}')$ is the Planck function at optical depth $\tau_{\nu}'$ and $d$ is the distance.

For PDS\,70c, we adopted $M_{\rm p}=4~M_{\rm Jup}$,  $M_{*}=M_{\odot}$ and orbital radius $r_{\rm p}=34$~au at $d=112.3$\,pc (DJ25). Setting the inner radius to $R_{\rm in}=1 R_{\rm Jup}$, the outer CPD radius is one-third of the Hill radius, $R_{\rm out} = 1/3 \times r_{\rm p} (M_{\rm p} / 3 M_{*} )^{1/3} \approx 1.2$\,au. Model parameters were fitted to ALMA multi-frequency fluxes data of PDS\,70c using the {\tt nautilus} package \citep{Lange2023MNRAS.525.3181L}.

\subsection{Generic CPD detection limit} \label{sec:generic_cpd_methodology}

Focusing on the molecular plasma emission, we modelled generic dusty and dust-free ($\zeta=0.01~\text{and}~0$) CPDs around 1 and 10\,$M_{\rm Jup}$ planets at orbital distances $r_{\rm p} \in \{5, 30, 80\}\,{\rm au}$. We adopted a distance of 140\,pc, representative of the Taurus star-forming region, a host-star mass of $1~M_{\odot}$ and a floor temperature of $T_{\rm floor}=20$\,K, (relevant for the dusty disc case, DJ25). We also adopted a minimum viscosity parameter of \(\alpha_{\rm min}=10^{-5.6}\), calibrated using the PDS~70c observations (Appendix~\ref{sec:alpha_min}).

To estimate the floor radio emission of a CPD we vary the accretion rate and magnetic field strength using the dust-free model. Following \citet{Hasegawa2021ApJ...923...27H}, for a given accretion rate, only a range of planetary magnetic field strengths allows for magnetospheric accretion. The truncation radius ($R_{\rm T}$), where the planetary magnetic pressure truncates the disc, must lie within a sufficiently ionised region, where the gas can couple to the magnetic field.  Physically, this requires a mid-plane temperature $T_{\rm c} \gtrsim 1000$~K where potassium is ionised \citep[][]{Asplund2009ARA&A..47..481A,Lide2008chcp.book.....L,Sarah2014MNRAS.440...89K}.

In DJ25, the CPD temperature is set by viscous heating and external irradiation, the latter scaling as $\dot{M}_{\rm p}^{1/4}$ in the inner disc. Although higher accretion rates generally warm the inner regions, a stronger magnetic field can increase the effective viscosity $\alpha(R)$ and lower the mid-plane temperature. We therefore require $R_{\rm in}<R_{\rm T}<R_{\rm T,1000}$, where $R_{\rm T,1000}$ is the radius at which $T_{\rm c}=1000$~K, which defines the combinations of $B_{\rm ps}$ and $\dot{M}_{\rm p}$ that permit magnetospheric accretion in the model. We caution that these limits neglect additional heating sources, such as the planetary corona, which may alter the thermal structure and radio emission of the CPD. We use the best-fit model for PDS\,70c to guide the choice of fiducial values and parameter ranges.

\section{Results} \label{sec:results}
In this section we present the updated best-fit parameters for  PDS~70c, by reproducing the multi-wavelength ALMA observations with the molecular plasma magnetised disc model. We also explore the radio emission of generic CPDs.

\subsection{PDS~70c best-fit and \Hh emitting mass} \label{sec:results_pds70}
\begin{figure*}
  \centering
\resizebox{0.75\hsize}{!}{\includegraphics{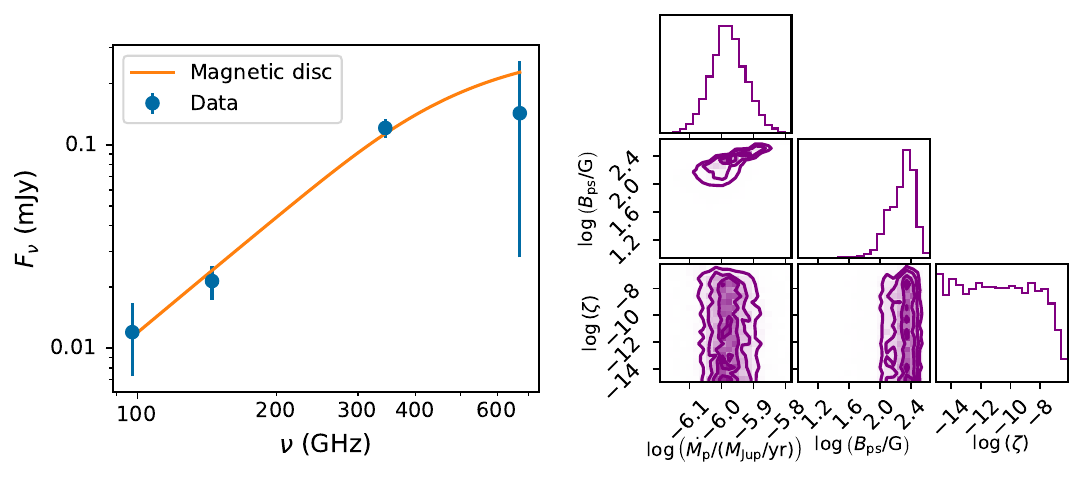}}
  \caption{Results from the magnetised disc model including molecular plasma opacity (free-free from metals, \Hm, and \Hh; bound-free from \Hm; and thermal dust). {\em Left}: Best fit to the PDS~70c fluxes from DJ25, with a partially optically thick free-free spectrum of $\alpha_{97.5}^{671}=1.55$. {\em Right}: Corner plot of the best-fit parameters $\log \left({\dot{M}_{\rm p}}/({M_{\rm Jup} \rm yr^{-1}})\right)=-5.95^{+0.04}_{-0.08}$ and $B_{\rm ps}=252^{+50}_{-102} \rm G$ at 1\,$\sigma$, with a strict upper limit on the dust-to-gas ratio of $\log(\zeta)<-5.97$. The minimum reduced $\chi^2$ is $1.33$.}
  \label{fig:mag_molecular}%
\end{figure*}

Including the \Hh contribution to the radio emission, gives new best fit values for the magnetised disc model of PDS~70c. The resulting spectral energy distribution (SED) is shown in Fig.~\ref{fig:mag_molecular}. We reproduce the observed SED with an accretion rate of $\dot{M}_{\rm p}\approx10^{-6}~M_{\rm Jup}\,\rm yr^{-1}$ and a planetary magnetic field strength of $B_{\rm ps}\approx 250$~G, both lower than the values obtained with the magnetised disc model in DJ25. However, the inferred accretion rate remains higher than estimates based on the H$\alpha$ line \citep{Zhou2025ApJ...980L..39Z}. These estimates could be reconciled by accounting for extinction effects \citep{Hashimoto2020AJ....159..222H}. Overall, the results indicate that free-free emission dominates the CPD signal, with an inferred upper limit on the dust-to-gas ratio of $\zeta<10^{-5.97}$.
\begin{figure}
  \centering
 \resizebox{\hsize}{!}{\includegraphics{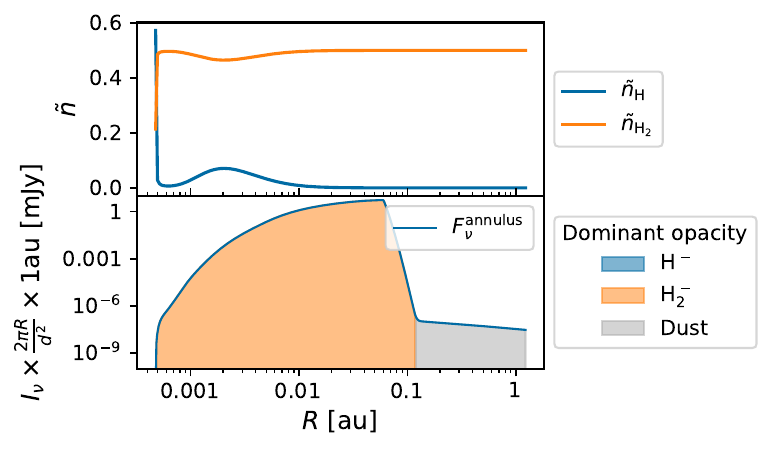}}
  \caption{{\em Top}: Mid-plane relative abundances of atomic (blue) and molecular (orange) hydrogen, normalised by the total hydrogen number density ($2n_{\rm H_2}+n_{\rm H}$, Appendix\,\ref{sec:abundance_H2}) as a function of radius. {\em Bottom}: Radial profile of the flux at Band~9 (671~GHz), normalised to 1~au. The integrated flux is 0.227~mJy. Shaded regions show the dominant opacity source: \Hm free-free (blue), \Hh free-free (orange) or thermal dust (grey). There are no regions dominated by \Hm, and the region dominated by thermal dust contribute only $2 \times 10^{-5}$\% of the total flux. The profiles are calculated using the best fit magnetised disc model for PDS\,70c.}
  \label{fig:H_H2_ratio}%
\end{figure}

Figure~\ref{fig:H_H2_ratio} presents the mid-plane relative abundances
of atomic and molecular hydrogen alongside the radial profile of the
flux density per annulus (defined as $F_\nu^{\rm annulus} = I_\nu(R) \times \frac{2\pi R}{d^2} \times 1\,\mathrm{au}$, from Eq.\,\ref{eq:F_tot}). Here the bulk luminosity  originates at $R_{\rm max}=0.059$\,au, corresponding to
the peak in the bottom panel. At this radius, the mid-plane
temperature $T_{\rm c} = 1351$\,K and mass density
$\rho \approx 2\times 10^{-8}\,\rm g \, cm^{-3}$ (see Fig.\,\ref{fig:profile_pds70c} for all the relevant profiles) match the regime where
hydrogen exists predominantly in molecular form. Consequently, the
primary opacity source is the free-free absorption of \Hh rather than
the \Hm contribution identified in
DJ25 with an emission measure of ${{\rm EM}(R_{\rm max})=10^{20.2}}~{\rm cm^{-6} au}$ (Eq.\,\ref{eq:EM_H2} for the definition).

To quantify the amount of gas associated with the \Hh luminosity, we
estimate the emitting mass within the disc volume between $R_{\rm in}$
and $R_{\rm max}$ ($\mathcal{D}(R_{\rm max})$) as
$M_{\rm emit} \approx \int_{\mathcal{D}(R_{\rm max})} n_{\rm e} \times
m_{\rm H_2} dV = 4.1 \times 10^{-12}~M_{\rm Jup}$, thus neglecting the
atomic and ionised regions of Hydrogen (from Fig.~\ref{fig:H_H2_ratio}, the \Hm luminosity from the
inner regions is negligible). Comparing
with the total mass of the CPD at $R_{\rm max}$:
$M_{\rm tot}(R_{\rm max}) = \int_{\mathcal{D}(R_{\rm max})} \rho dV = 1.1 \times
10^{-2}~M_{\rm Jup}$, we have an emitting mass fraction of
$f_{\rm emit}=M_{\rm emit}/M_{\rm tot} \approx 3.7 \times 10^{-10}$,
which is slightly larger than the ionisation fraction
$f(R_{\rm max}) \approx 2.6\times 10^{-10}$ (Fig.\,\ref{fig:profile_pds70c}).

\subsection{Generic CPDs} \label{sec:generic_cpd}

\begin{figure}[t]
  \centering
  \includegraphics[width=0.9\linewidth]{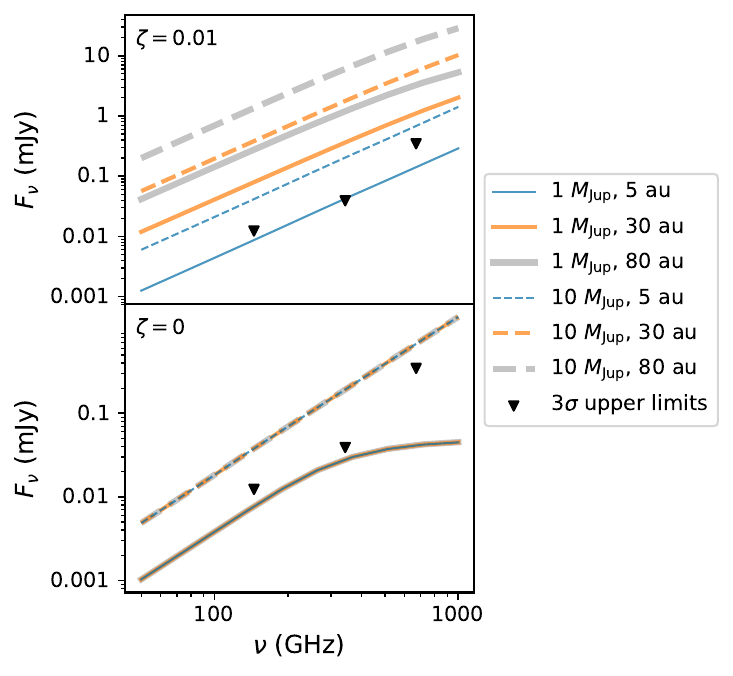}
  \caption{SEDs for generic CPDs around $1\,M_{\rm Jup}$ and $10\,M_{\rm Jup}$ planets (solid and dashed lines) at orbital distances $r_{\rm p} \in \{5, 30, 80\}\,{\rm au}$ (colours blue, orange and grey respectively).  The black arrows indicate the 3~$\sigma$ detection in ALMA Bands~4, 7 and 9 from DJ25. For each CPD, we fix the accretion rate to $10^{-6}\,M_{\rm Jup}\,\rm yr^{-1}$ and the planetary magnetic field strength to $B_{\rm p}=600 \,\rm G$ for the 10~$M_{\rm Jup}$ planet and $B_{\rm p}=90 \,\rm G$ for the 1~$M_{\rm Jup}$ planet. The fluxes are calculated following Sec.\,\ref{sec:new_model}. In dust-free discs, the flux originates from the inner $R \lesssim 0.1\,{\rm au}$ and is independent of $r_{\rm p}$, collapsing the six curves into two.}
  \label{fig:generic_seds}
\end{figure}

The SED for generic CPDs with planetary masses of 1 and
10~$M_{\rm Jup}$, at different orbital radius
($r_{\rm p}=5,~30~\rm and ~80~au$) and dust-to-gas ratios of
$10^{-2}~\rm and ~ 0$ are shown in Fig.\,\ref{fig:generic_seds}. For
the dusty disc case, the emission is dominated by thermal dust and the
total flux strongly depends on the size of the CPD. In contrast, the dust-free disc is dominated by
free-free emission from the ionised gas, and its flux does not depend
on the orbital radius. This is expected, since most of the emission
stems from the inner part of the disc and decouples from the Hill
radius. We notice that the 1~$M_{\rm Jup}$ case reaches the
optically thin regime at higher frequencies, where the spectrum
flattens.

The PDS\,70c observational setup serves here as an indication of the
current baseline ALMA capabilities.  Fig.\,\ref{fig:generic_seds}
compares the SEDs of the generic CPDs with a fixed accretion rate ($\dot{M}_{\rm p}=10^{-6}~M_{\rm Jup} {\rm yr}^{-1}$) with the 3~$\sigma$ upper limits
in ALMA Bands~4, 7 and 9 (145, 343.5 and 671~GHz). In the dusty disc
($\zeta=0.01$), even a 1\,$M_{\rm Jup}$ planet at 5~au could be
detectable in Band~7. Conversely, in the dust-free disc ($\zeta=0$), a
1\,$M_{\rm Jup}$ planet is too faint to be detected, particularly at
higher frequencies and only the 10~$M_{\rm Jup}$ planet CPD
could be detected.

\begin{figure}
   \centering
   \includegraphics[width=0.7\linewidth]{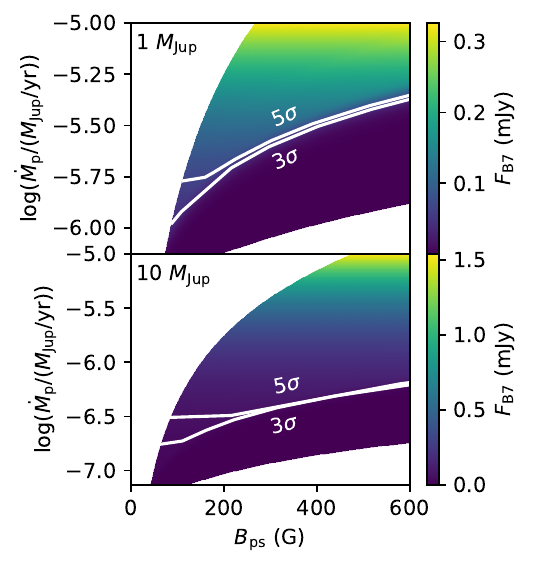}
   \caption{Flux of the CPD in ALMA Band~7 for a 1~$M_{\rm Jup}$ (upper panel) and a 10~$M_{\rm Jup}$ (lower panel) planet, as a function of the accretion rate $\dot{M}_{\rm p}$ and the planetary magnetic field strength $B_{\rm ps}$. The solid white lines show the Band~7 detection limits at $3~\sigma$ and $5~\sigma$. White areas mark regions of parameter space where magnetospheric accretion does not occur (see Sec.~\ref{sec:generic_cpd_methodology}).}
   \label{fig:flux_B7}
\end{figure}
\begin{table*}[h]
  \caption{Minimum conditions for a $3~\sigma$ Band~7 detection of the CPD, for each planet mass.}
\label{tab:min_mdot}
\centering
\begin{tabular}{cccccccccc}
\hline\hline
$M_{\rm p}$ & $\log\left(\frac{\dot{M}_{\rm p}}{M_{\rm Jup}\,{\rm yr}^{-1}} \right)$ & $B_{\rm ps}$ & $R_{\rm max}$ & $T_{\rm c}(R_{\rm max})$ & $\rho(R_{\rm max})$ & $\log \left( \frac{{\rm EM}(R_{\rm max})}{\rm cm^{-6} au} \right)$ & $M_{\rm emit}$ & $f_{\rm emit}$ & $f(R_{\rm max})$ \\
$(M_{\rm Jup})$ & & (G) & (au) & (K) & (g\,cm$^{-3}$) & &  ($M_{\rm Jup}$) & & \\
\hline
1  & $-5.98$ & 86 & 0.041 & 1401 & $4.2\times 10^{-8}$ & 20.4 & $2.6\times10^{-12}$ & $2.8\times10^{-10}$ & $5.3\times10^{-10}$ \\
10 & $-6.76$ & 62 & 0.036 & 1560 & $9.5\times 10^{-8}$ & 21.2 & $3.2\times10^{-11}$ & $5.1 \times10^{-9}$ & $2.3\times10^{-9}$ \\
\hline
\end{tabular}
\end{table*}
Fig.~\ref{fig:flux_B7} shows the Band~7 flux of the CPD across the
range of magnetic field strengths and accretion rates that allow
magnetospheric accretion. Table~\ref{tab:min_mdot} lists the minimum
accretion rate for a $3~\sigma$ detection and the corresponding CPD
properties. In both cases $f_{\rm emit} \sim f(R_{\rm max})$ indicating that most of the inner CPD has a stable ionisation fraction. However, we can notice that the 10~$M_{\rm Jup}$ planet has a much larger $M_{\rm emit}$ which contrasts with PDS~70c (Sec.~\ref{sec:results_pds70}) and is due to its significantly stronger magnetic
field resulting from the SED fit, which enhances viscous dissipation in the inner disc and lowers the mid-plane temperature, limiting the emitting mass. By the same argument, we notice that the non-detection for the generic CPD of 1~$M_{\rm Jup}$ on Fig.\,\ref{fig:generic_seds} is due to the chosen $B_{\rm ps}$ which was higher than the detection limit for similar accretion rates ($\sim 10^{-6}~M_{\rm Jup} {\rm yr}^{-1}$).

Interestingly, the 1 and 10~$M_{\rm Jup}$ cases have similar
$R_{\rm max}$, $\rho(R_{\rm max})$ and $T_{\rm c}(R_{\rm max})$. Because the
bulk of the emission originates from the optically thick region of the
CPD (${\rm EM} > 10^{20-21}~\rm cm^{-6} au$), the flux scales with $T_{\rm c}$ and the emitting surface
$\approx \pi R_{\rm max}^2$. For each accretion rate, the magnetospheric accretion criterion \citep{Hasegawa2021ApJ...923...27H} only allows a range of $B_{\rm ps}$, which regulates the inner temperatures of the CPD. As a result, the temperature in the optically
thick emitting region is effectively anchored around
$T_{\rm c}(R_{\rm max}) \sim 1250$-$2500$\,K (see Figs.\,\ref{fig:profile_pds70c}, \ref{fig:profile_1Mj} and \ref{fig:profile_10Mj}). Consequently, the
emitting area becomes the dominant parameter for the total continuum
flux.

\section{Conclusions} \label{sec:conclusion}

In a magnetised CPD viscous dissipation is moderate, and most of the disc gas is molecular. The collisional
ionisation of alkali metals is a source of residual ionisation. For a
dust-deprived medium, the bulk radio opacity stems from the \Hh
continuum, i.e.  radiation from a molecular plasma.

The optically thin \Hh free-free radiation at higher frequencies is a
possible explanation for the SED of PDS~70c and its Band\,9 drop.  Any
steeper component is negligible, and the dust-to-gas ratio must be
very low, $\log(\zeta)<-5.97$, as in the other constant-$\alpha$ disc free-free model discussed in DJ25.

We propose that molecular plasma radiation represents the absolute
radio ``floor'' emission for accreting giant protoplanets. It stems
from the inner parts of the CPD, so is independent of the stellar
orbital radius for a given accretion rate $\dot{M}_{\rm p}$ and planetary surface
magnetic field strength $B_{\rm ps}$. 

The observability of generic CPDs depends on $\dot{M}_{\rm p}$ and
$B_{\rm ps}$. Planet masses of 1~$M_{\rm Jup}$ and 10~$M_{\rm Jup}$ are
detectable with ALMA in Band~7 down to
$\dot{M}_{\rm p} = 10^{-6}~M_{\rm Jup}\,{\rm yr}^{-1}$ (or
$R_{\rm max} = 0.041$~au) and
$\dot{M}_{\rm p} = 10^{-6.8}~M_{\rm Jup}\,{\rm yr}^{-1}$ (or
$R_{\rm max} = 0.036 $~au) respectively.  The corresponding emitting masses
(Sec.\,\ref{sec:generic_cpd}) are
$M_{\rm emit} \lesssim 10^{-10}~M_{\rm Jup}$ in both cases. Relative
to the total CPD mass, $M_{\rm emit}$ can be understood as an average
ionisation fraction. In a conservative approach to
observability we considered the minimum $B_{\rm ps}$ to trigger
magnetospheric accretion, when the bulk \Hh luminosity is optically
thick and the magnetospheric accretion requirements force a fairly constant
$T_{\rm e} \gtrsim 1000$\,K.

The floor radio signal from CPDs is thus determined by
$\dot{M}_{\rm p}$, which controls the emitting area
($R_{\rm max}\approx 0.04$~au) rather than $M_{\rm emit}$, which is
degenerate with $B_{\rm ps}$. Therefore, the widespread non-detection
of sub-millimetre CPDs, isolated from the circumstellar disc at radio
wavelengths, constrains the accretion rate of bodies massive
enough to carve a gap.

\begin{acknowledgements}
  We thank the anonymous referee for constructive comments that improved this analysis and the clarity of the letter. O.D. and S.C. acknowledge support from Agencia Nacional de Investigaci\'on y Desarrollo de Chile (ANID) given by FONDECYT regular grant 1251456, ANID MAGISTER NACIONAL BECAS CHILE/2025-22250525. 
\end{acknowledgements}

\bibliographystyle{aa}
\bibliography{refs} 

\begin{appendix}

\section{Molecular hydrogen abundance}\label{sec:abundance_H2}

To calculate the number density of \Hh, we start with the chemical reaction
\begin{equation}
  2 \rm H + M \leftrightarrows H_2 + M,
 \label{eq:reaction}
\end{equation}
where M is just a third body of arbitrary stoichiometry. And we calculate the adimensional equilibrium constant following \citet[their Chap.~7]{Heng2017eatc.book.....H}
\begin{equation}
  K_{\rm eq}=\exp{\left( \frac{-\Delta G_0}{\mathcal{R} T} \right)},
\end{equation}
where $\Delta G_0$ is the difference in the Gibbs free energies of formation between the reactants and products and $\mathcal{R}$ is the specific gas constant. On \citet[their appendix D]{Heng2017eatc.book.....H} one can find tabulated data of the molar Gibbs free energy ($G_{\rm H}$) at the reference pressure ($P_0=n_0 \kB T= 1$\,bar) and having $\Delta G_0=-2 G_{\rm H}$  the adimensional equilibrium constant is
\begin{equation}
  K_{\rm eq}=\exp{\left( \frac{2 G_{\rm H}}{\mathcal{R_{\rm univ}} T} \right)}.
\end{equation}
Then, the dimensional equilibrium constant is related to the adimensional equilibrium constant by
\begin{equation}
  K'_{\rm eq}=\frac{n_{\rm H_2}}{n_{\rm H}^2}=K_{\rm eq} \, n_0^{-1},
  \label{eq:Keq}
\end{equation}
and using that the total number density of hydrogen is
\begin{equation}
  2n_{\rm H_2}+n_{\rm H}=a_1 n,
  \label{eq:molecular_plus_atomic}
\end{equation}
 with $a_1$ the hydrogen abundance, one can obtain a quadratic equation for the number density of hydrogen
\begin{equation}
  2 K'_{\rm eq} n_{\rm H}^2+n_{\rm H}-n a_1=0,
\end{equation}
with the positive solution
\begin{equation}
  n_{\rm H}=\frac{-1+\sqrt{1+8 K'_{\rm eq} n a_1}}{4 K'_{\rm eq}}.
\end{equation}
By defining $K'=K'_{\rm eq} n a_1$ we have that the relative number density of atomic H with respect the total number density of H ($n a_1$) is
\begin{equation}
  \tilde{n}_{\rm H}=\frac{n_{\rm H}}{n a_1}=\frac{-1+\sqrt{1+8 K'}}{4 K'},
  \label{eq:normalized_n_H}
\end{equation}
where $K'$ can be obtained by Eq.\,\ref{eq:Keq} and simplified using the ideal gas law
\begin{equation}
  K'=K_{\rm eq} n_0^{-1} n a_1=\exp{\left( \frac{2 G_{\rm H}}{\mathcal{R_{\rm univ}} T} \right)} \frac{P}{P_0} a_1,
  \label{eq:K_prime}
\end{equation}
with $P_0=1$\,bar the reference pressure. With this, at a given temperature and total number density, we calculate the total pressure ($P=n \kB T$) and ratio of atomic vs. molecular hydrogen using Eq.\,\ref{eq:normalized_n_H}, recalling that the total number density can be calculated with Eq.\,\ref{eq:molecular_plus_atomic} in all the CPD.

\section{Ionisation fraction} \label{sec:ionisation_frac}
The ionisation fraction is 
\begin{equation}
  f=\frac{n_{\rm e}}{n},
 \end{equation}
 where $n_{\rm e}$ is the free electron number density and $n$ is the total number density ($n=\frac{\rho}{\mu m_{\rm H}}$). We  need to consider the free electrons coming from metals and the  \Hm abundance, that both  contribute to the net negative charge. The neutrality condition is
\begin{equation}
  n_{{\rm e}}+n_{{\rm H}^{-}} = \sum_i n_{\rm i},
  \label{eq:new_neutrality}
\end{equation}
where the number density of \Hm is calculated using the Saha equation
\begin{equation}
  \frac{n({\rm H})}{n({\rm H^{-}})}=\frac{2 {\rm Q_{\rm H}}}{n_{\rm e}{\rm Q_{\rm H^-}}} \left( \frac{2 \pi m_{\rm e} \kB T}{h^2} \right)^{3/2} \exp \left(-\frac{\chi}{\kB T}\right).
  \label{eq:saha}
\end{equation}
The terms  $\rm Q_{\rm H}$ and $\rm Q_{\rm H^-}$ correspond to the
partition function of H and \Hm, $m_{\rm e}$ is the electron mass,
$\kB$ is the Boltzmann constant, $h$ is the Planck constant and
$\chi=0.7542$~eV is the photo-detachment threshold of \Hm
\citep[][]{Frolov2015EPJD...69..132F}. The number densities of H and
H$_2$  are coupled via Eq.\,\ref{eq:molecular_plus_atomic}.


\section{The parametric disc model and dust optical depth} \label{sec:cpd_model}
In a steady state viscously accreting disc a relation between the accretion rate $\dot{M}_{\rm p}$ and the surface density $\Sigma$ appears by conservation of angular momentum \citep[][]{Alessio1998ApJ...500..411D,Zhu2018MNRAS.479.1850Z}
\begin{equation} \Sigma = \frac{\dot{M}_{\rm p}}{3\pi \nu} \left[ 1 - \left(\frac{R_{\rm in}}{R}\right)^{1/2} \right], 
  \label{eq:surface_density}
\end{equation}
where $R_{\rm in}$ is the inner disc radius (set to $1\,R_{\rm Jup}$), $\dot{M}_{\rm p}$ is the planetary mass accretion rate, and $\nu = \alpha c_{\rm s} H$ is the kinematic viscosity where $\alpha$ is the adimensional viscosity parameter \citep[in this case calculated using the magnetised disc, ][]{Hasegawa2021ApJ...923...27H}. Here, $c_{\rm s} = \sqrt{\kB T_{\rm c} / \mu m_{\rm p}}$ is the isothermal sound speed evaluated at the mid-plane temperature $T_{\rm c}$, $\mu = 2.3$ is the mean molecular weight (typical in \Ht regions), $H = c_{\rm s} / \Omega$ is the vertical scale height and $\Omega$ the Keplerian angular velocity.

Assuming hydrostatic equilibrium in the vertical direction, the 3D gas volume density profile $\rho(R, z)$ follows a Gaussian distribution
\begin{equation}
  \rho(R, z) = \frac{\Sigma(R)}{\sqrt{2\pi} H(R)} \exp\left( -\frac{z^2}{2 H(R)^2} \right).
  \label{eq:gas_density_3d}
\end{equation}
Assuming the dust and gas are well-mixed vertically, the dust mass density is $\rho_{\rm dust}(R,z) = \zeta \cdot \rho(R,z)$, where $\zeta$ is the dust-to-gas mass ratio. Following \citet{Andrews2012ApJ...744..162A}, the mm-wavelength dust opacity per unit gas mass is
\begin{equation}
  \kappa_{\rm mm}(\lambda) = 3.4 \, \zeta \times \left(\frac{0.87\,\mathrm{mm}}{\lambda} \right) \,\mathrm{cm^2 \, g^{-1}}.
\end{equation}
Integrating vertically along the line of sight, the thermal dust optical depth $\tau_{\rm dust}(R, z, \nu)$ at height $z$ becomes 
\begin{equation}
  \tau_{\rm dust}(R, z, \nu) = \int_{z}^{\infty} \rho(R, z') \kappa_{\rm mm}(\nu) \, dz' = \zeta \cdot \kappa_{\rm mm, 0}(\nu) \int_{z}^{\infty} \rho(R, z') \, dz', \
\end{equation}

where $\kappa_{\rm mm, 0} = 3.4 \times(0.87\,\mathrm{mm}/\lambda)\,\mathrm{cm^2\,g^{-1}}$. This is the same as Eq.\,\ref{eq:tau-dust} but makes explicit the direct linear dependence of $\tau_{\rm dust}$ on $\zeta$.

\section{CPDs profiles} \label{sec:cpd_profile}
For completeness, here we summarise the analytical equations governing the 3D structure of the circumplanetary disc (CPD), adapted from \citet{Hubeny1990ApJ...351..632H,Zhu2018MNRAS.479.1850Z,Hasegawa2021ApJ...923...27H} and DJ25.

\subsection{Temperature and density}
We start from the steady state disc from Appendix~\ref{sec:cpd_model}, where the 2-D and 3-D mass densities are given by Eqs.~\ref{eq:surface_density} and \ref{eq:gas_density_3d}. This equations depends on the viscosity
\begin{equation}
  \nu(R) = \alpha(R) c_{\rm s}(R) H(R) = \alpha(R) \frac{\mathcal{R} T_{\rm c}(R)}{\mu \Omega_{\rm K}(R)},
    \label{eq:viscosity}
\end{equation}
where $\mathcal{R}$ is the ideal gas constant. We have the sound speed $c_{\rm s} = \sqrt{\kB T_{\rm c} / \mu m_{\rm p}}$, mean molecular weight $\mu = 2.3$, and Keplerian frequency $\Omega_{\rm K} = \sqrt{G M_{\rm p} / R^3}$.

We notice that the density depends on the temperature. From internal viscous dissipation and external irradiation the mid-plane temperature is
\begin{equation}
  T_{\rm c}^4(R) = \frac{3}{8} T_{\rm eff}^4(R) \tau_R(R) + T_{\rm ext}^4(R).
  \label{eq:Tc}
\end{equation}
Where the viscous effective temperature is
\begin{equation}
  T_{\rm eff}^4(R) = \frac{3 G M_{\rm p} \dot{M}_{\rm p}}{8\pi \sigma R^3} \left[ 1 - \left(\frac{R_{\rm in}}{R}\right)^{1/2} \right].
\end{equation}
The Rosseland optical depth is $\tau_{\rm R}(R) = \frac{1}{2} \kappa_{\rm R} \Sigma(R)$ (with $\kappa_{\rm R} = 10~\text{cm}^2\text{g}^{-1}$). And the external temperature is $T_{\rm ext}^4 = T_{\rm floor}^4 + T_{\rm irr}^4$, with $T_{\rm floor} = 27~\text{K}$ for the fit of PDS~70c (Sec.~\ref{sec:results_pds70}) and $T_{\rm floor} = 20~\text{K}$ for the generic CPDs (Sec.~\ref{sec:generic_cpd}).

Following \citet{Zhu2018MNRAS.479.1850Z}, we notice that the temperature also depends on the surface mass density $\Sigma(R)$, so we simplified the problem assuming only one temperature dominates the surface density equation (viscous heating or external). From the obtained surface mass density one can calculate the mid-plane temperature using Eq.\ref{eq:Tc}.

Finally, from \citet{Hubeny1990ApJ...351..632H} the vertical temperature stratification $T(R,z)$ under vertical radiative equilibrium is given by
\begin{equation} T^4(R, z) = \frac{3}{8} T_{\rm eff}^4(R) \, \tau_{\rm R}(R, z) + T_{\rm ext}^4(R), \end{equation}
where $\tau_{\rm R}$ is the Rosseland mean optical depth at z
\begin{equation}
\tau_{\rm R}(R,z) = \int_{z}^{\infty} \rho(R, z') \kappa_{\rm R} dz',
\end{equation}
and $\rho(R, z)$ is given by Eq.\,\ref{eq:gas_density_3d}.
\subsection{Magnetic field and variable viscosity}
From the magnetised disc model \citep{Hasegawa2021ApJ...923...27H}, the planet dipolar magnetic field $B_{\rm p}(R) = B_{\rm ps} \left(\frac{R_{\rm p}}{R}\right)^3$ sets a radially variable viscosity parameter $\alpha_{\rm m}(R)$
\begin{equation}
  \alpha_{\rm m}(R) = 11 \, \beta(R)^{-0.53}
  \label{eq:alpha_mag}
\end{equation}
where $\beta(R) = \frac{\rho_0(R) c_{\rm s}^2(R)}{B_{\rm p}^2(R) / 8\pi}$ is the mid-plane plasma beta, and $\rho_0(R) = \frac{\Sigma(R) \Omega_K(R)}{\sqrt{2\pi} c_s(R)}$ is the mid-plane volume mass density. The equation requires magnetospheric accretion $R_{\rm in} < R_{\rm T} < R(T_{\rm c} = 1000~\text{ K})$, ensuring the gas is hot enough to collisionally ionise alkali metals (K, Na) and couple to the magnetic field.

Since this $\alpha(R)$ decreases with the radius, we set a lower limit $\alpha_{\rm min}=10^{-5.6}$, obtained from exploration of parameters in Appendix~\ref{sec:alpha_min}.

\subsection{Resulting profiles} \label{sec:resulting_prof}
\begin{figure}[h]
  \centering
  \resizebox{\hsize}{!}{\includegraphics{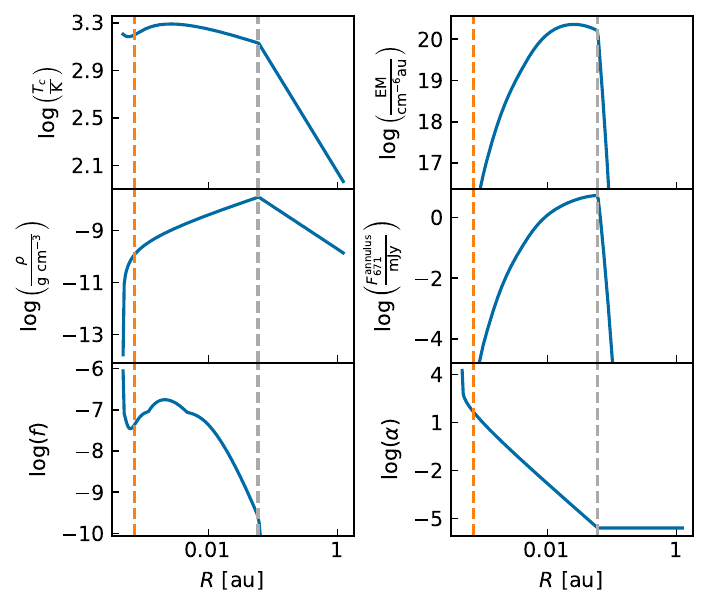}}
  \caption{Physical conditions of the best-fit CPD model of PDS~70c using the magnetised disc model.  Here, $T_{\rm c}$ is the mid-plane temperature, $\rho$ is the mid-plane mass density, $f$ is the mid-plane ionisation fraction, EM is the emission measure calculated using Eq.\,\ref{eq:EM_H2}, $F_{671}^{\rm annulus}$ is the flux per annulus at Band\,9 (671~GHz) introduced in Sec.\,\ref{sec:results_pds70} and $\alpha$ is the variable viscosity parameter. The vertical dashed orange and grey lines mark the truncation radius, $R_{\rm T} = 1.49\,R_{\rm Jup}$ and $R_{\rm max}=0.059$~au, respectively. The total disc mass is $2.6\,M_{\rm Jup}$.}
  \label{fig:profile_pds70c}%
\end{figure}

Fig.\,\ref{fig:profile_pds70c} shows the relevant radial profiles of the best-fit CPD for PDS~70c. Since the dominant opacity source is \Hh (see Fig.\,\ref{fig:H_H2_ratio}), we can approximate the total optical depth $\tau_{\nu}^{\rm tot} \approx \tau_{\nu}^{{{\rm H_2}^{-}}_{\rm ff}}$ where
\begin{equation}
  \tau_{\nu}^{{{\rm H_2}^{-}}_{\rm ff}}=\int_{-\infty}^{\infty} P_{\rm e} n_{\rm H_2} \kappa_{\rm ff}^{\rm H_2^-}(\nu),
  \label{eq:optical_depth_H2-}
\end{equation}
with $P_{\rm e}$ the free electron pressure, $n_{\rm H_2}$ the number density of \Ht and $\kappa_{\rm ff}^{\rm H_2^-}(\nu)$ the free-free opacity of \Hh from \citet{John1994MNRAS.269..865J} introduced in Sec.\,\ref{sec:new_model}. Inspired from this, we define the emission measure (EM) as
\begin{equation}
  {\rm EM}(R)=\int_{-\infty}^{\infty} n_{\rm e}(R,z)  n_{\rm H_{2}}(R,z) dz,
  \label{eq:EM_H2}
\end{equation}
where $n_{\rm e}(R,z)$ and $n_{\rm H_{2}}(R,z)$ are the number densities of free electrons and molecular hydrogen, respectively.

\begin{figure}[h]
  \centering
  \resizebox{\hsize}{!}{\includegraphics{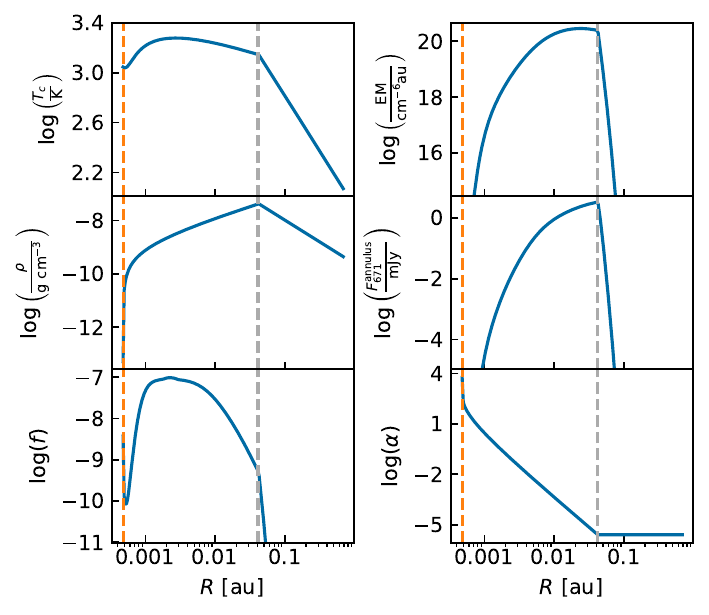}}
  \caption{Physical conditions of the $1~M_{\rm Jup}$ planet CPD model with a $3~\sigma$ detection in Band~7 (from Table\,\ref{tab:min_mdot}).  Annotations follow Fig.\,\ref{fig:profile_pds70c}. The truncation radius is $R_{\rm T} = 1\,R_{\rm Jup}$ and $R_{\rm max}=0.041$~au. The total disc mass is $1.6\,M_{\rm Jup}$.}
  \label{fig:profile_1Mj}%
\end{figure}

\begin{figure}[h]
  \centering
  \resizebox{\hsize}{!}{\includegraphics{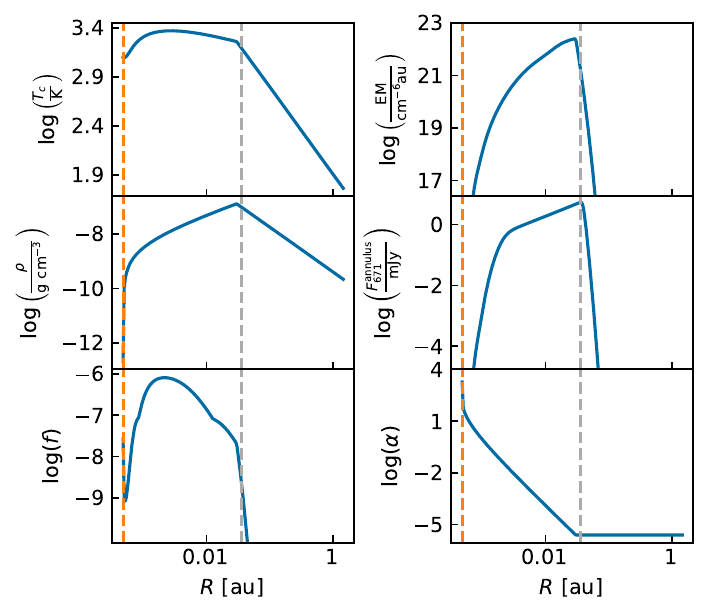}}
  \caption{Physical conditions of the $10~M_{\rm Jup}$ planet CPD model with a $3~\sigma$ detection in Band~7.  Annotations follow Fig.\,\ref{fig:profile_pds70c}. The truncation radius is $R_{\rm T} = 1\,R_{\rm Jup}$ and $R_{\rm max}=0.036$~au. The total disc mass is $2.6\,M_{\rm Jup}$.}
  \label{fig:profile_10Mj}%
\end{figure}

Figs.\,\ref{fig:profile_1Mj} and \ref{fig:profile_10Mj} shows the relevant radial profiles for the generic CPDs of Table\,\ref{tab:min_mdot}.

We can see for all the profiles that $R_{\rm max}$ is close to the drop in the emission measure (${\rm EM} \lesssim 10^{20-21}~{\rm cm^{-6}au}$), which is directly related with the optical depth from Eq.\,\ref{eq:optical_depth_H2-}
\section{The floor viscosity} \label{sec:alpha_min}
In DJ25, the dimensionless viscosity parameter $\alpha(R)$ decreases with radius, reaching unrealistically low values in the outer CPD. A minimum value $\alpha_{\rm min}$ is needed. Here, we investigate how varying this viscosity floor affects the best-fitting model and the resulting emission properties of PDS~70c.

\begin{figure*}
  \centering
\resizebox{0.75\hsize}{!}{\includegraphics{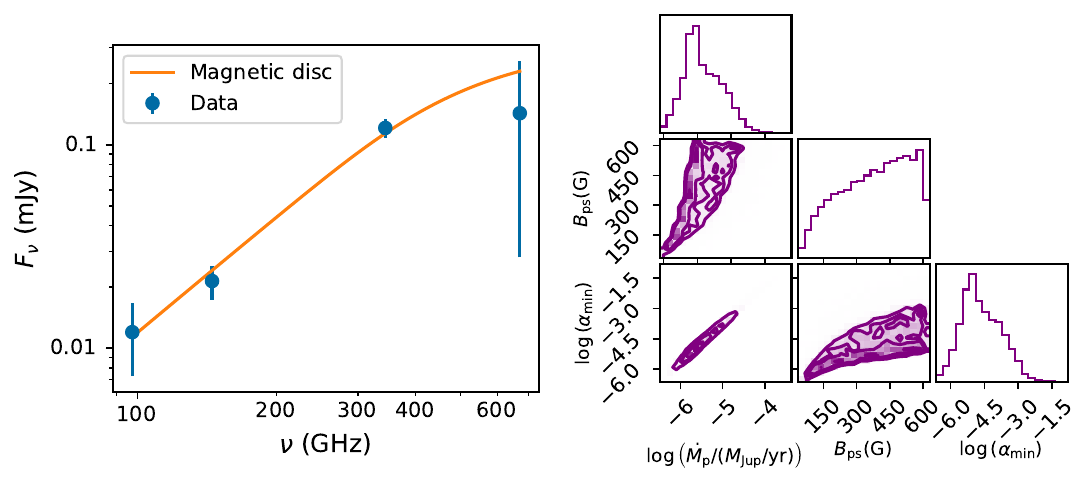}}
  \caption{Annotations follow Fig.\,\ref{fig:mag_molecular}. {\em Left}: Best fit to the PDS~70c fluxes from DJ25, with a partially optically thick free-free spectrum of $\alpha_{97.5}^{671}=1.56$. {\em Right}: Corner plot of the best-fit parameters $\log \left({\dot{M}_{\rm p}}/({M_{\rm Jup} \rm yr^{-1}})\right)=-5.97^{+0.82}_{-0.19}$, $B_{\rm ps}=234^{+274}_{-99} \rm G$ and  $\log(\alpha_{\rm min})=-5.64^{+1.61}_{-0.37}$ at 1\,$\sigma$. The minimum reduced $\chi^2$ is $1.33$.}
  \label{fig:flux_alpha_min}%
\end{figure*}

Firstly, we estimate the best $\alpha_{\rm min}$ using the PDS~70c ALMA data. Fig.~\ref{fig:flux_alpha_min} shows the best fit parameters for PDS~70c. We leave the accretion rate, $B_{\rm ps}$, and $\alpha_{\rm min}$ as free parameters, while fixing the dust-to-gas ratio to $\zeta=0$. To discourage solutions with excessively large magnetic fields, we apply a penalty function for $B_{\rm ps}>600$~G,
\begin{equation}
    f(B_{\rm ps}) = 10\times \left(\frac{600-B_{\rm ps}(\rm G)}{0.1}\right)^2.
\end{equation}
The most probable value is $\alpha_{\rm min}\approx 10^{-5.6}$, with the upper and lower values at  1~$\sigma$ confidence intervals of $\alpha_{\min} \in [10^{-6},10^{-4}]$.

\begin{figure}
   \centering
   \includegraphics[width=0.7\linewidth]{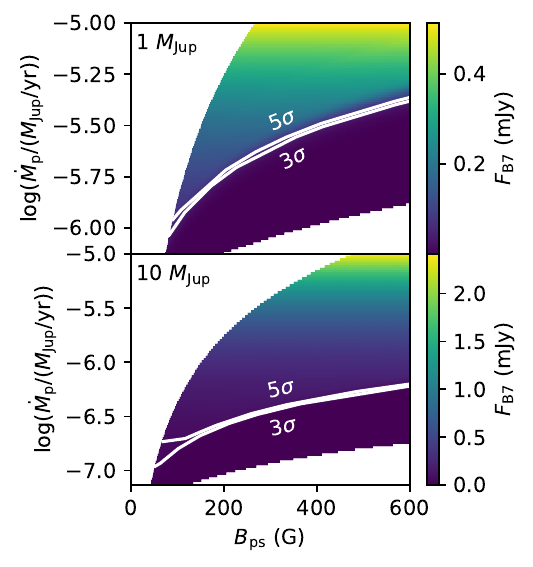}
   \caption{Flux of the CPD in ALMA Band~7 for a 1~$M_{\rm Jup}$ (upper panel) and a 10~$M_{\rm Jup}$ (lower panel) planet, changing $\alpha_{\rm min}=10^{-6}$. Annotations follow Fig.\,\ref{fig:flux_B7}.}
   \label{fig:flux_B7_1e-6}
 \end{figure}

\begin{figure}
   \centering
   \includegraphics[width=0.7\linewidth]{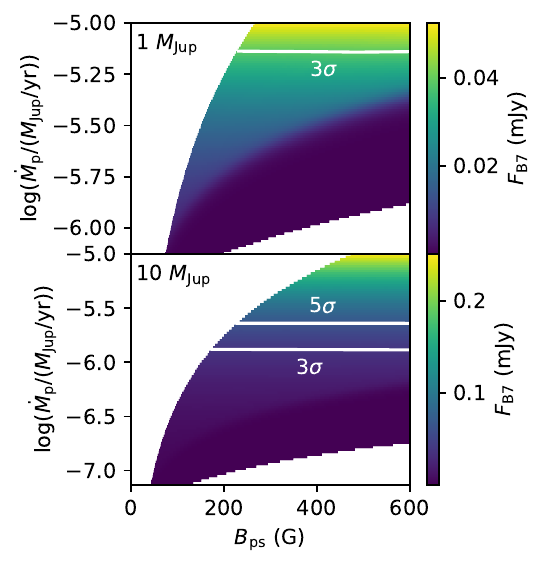}
   \caption{Flux of the CPD in ALMA Band~7 for a 1~$M_{\rm Jup}$ (upper panel) and a 10~$M_{\rm Jup}$ (lower panel) planet, changing $\alpha_{\rm min}=10^{-4}$. Annotations follow Fig.\,\ref{fig:flux_B7}.}
   \label{fig:flux_B7_1e-4}
 \end{figure}

For the generic CPD models, we investigate how varying this viscosity floor affects our results. Figs.\,\ref{fig:flux_B7_1e-6} and \ref{fig:flux_B7_1e-4} show the expected Band~7 fluxes for 1 and 10~$M_{\rm Jup}$ planets by taking the limits of $\alpha_{\rm min} =10^{-6}\,{\rm and} ~10^{-4}$, respectively. We notice that CPDs with higher $\alpha_{\rm min}$  require higher accretion rates to be detectable.

Crucially, as summarised in Table~\ref{tab:min_mdot_alpha}, the key parameters governing the radio emission, $R_{\rm max} \approx 0.033 - 0.046\,{\rm au}$ and the mid-plane temperature $T_{\rm c}(R_{\rm max}) \approx 1750 - 1980\,{\rm K}$ remain stable across different accretion rates, magnetic field strengths, and choices of $\alpha_{\rm min}$. Furthermore, because $R_{\rm max}$ is located in the inner disc the sharp transition in thermal emission at $R_{\rm max}$ is physically dictated by the optical depth drop ($\tau_\nu \ll 1$, i.e. ${\rm EM} \lesssim 10^{20-21}~{\rm cm^{-6}au}$ from Appendix~\ref{sec:resulting_prof}) rather than being an artefact of the outer $\alpha_{\rm min}$ floor. Confirming that our primary conclusions regarding the origin and magnitude of the molecular plasma radio emission are robust against variations in $\alpha_{\rm min}$.

For the generic CPD models, we investigate how variations in the viscosity floor affect the predicted radio emission. Figs.~\ref{fig:flux_B7_1e-6} and \ref{fig:flux_B7_1e-4} show the expected Band~7 flux densities for 1 and 10\,$M_{\rm Jup}$ planets, adopting \(\alpha_{\rm min}=10^{-6}\) and \(10^{-4}\), respectively. The latter corresponds to the upper \(1\sigma\) limit inferred from our SED fitting of PDS~70c. We find that CPDs with higher values of \(\alpha_{\rm min}\) require higher accretion rates to reach the same detection threshold.

Nevertheless, as summarised in Table~\ref{tab:min_mdot_alpha}, the properties of the main emitting region remain relatively stable across the explored $\dot{M}_{\rm p}$, $B_{\rm ps}$ and $\alpha_{\rm min}$. In particular, \(R_{\rm max}\) varies between approximately 0.033 and 0.046\,au, while the corresponding mid-plane temperature remains within \(T_{\rm c}(R_{\rm max}) \approx 1750 - 1980\) K. Moreover, since \(R_{\rm max}\) lies in the inner disc, the sharp transition in the thermal emission at this radius is primarily determined by the drop in optical depth (\(\tau_\nu<1\)), corresponding to \({\rm EM}\lesssim10^{20-21}\,\mathrm{cm^{-6}\,au}\), rather than by the viscosity-floor prescription in the outer disc. These results therefore indicate that, although the predicted detectability depends on the adopted \(\alpha_{\rm min}\), our main conclusions regarding the origin and magnitude of the molecular plasma radio emission are robust against variations in this parameter.
 
 \begin{table*}[h]
\caption{Minimum conditions for a $3~\sigma$ Band~7 detection of the CPD, as a function of planet mass, for different values of $\alpha_{\rm min}$. The results correspond to Figs.~\ref{fig:flux_B7_1e-6} ($\alpha_{\rm min}=10^{-4}$) and \ref{fig:flux_B7_1e-4} ($\alpha_{\rm min}=10^{-6}$).}
\label{tab:min_mdot_alpha}
\centering
\begin{tabular}{ccccccccccc}
\hline\hline
$\alpha_{\rm min}$ & $M_{\rm p}$ & $\log\left(\frac{\dot{M}_{\rm p}}{M_{\rm Jup}\,{\rm yr}^{-1}} \right)$ & $B_{\rm ps}$ & $R_{\rm max}$ & $T_{\rm c}(R_{\rm max})$ & $\rho(R_{\rm max})$ &  $\log \left( \frac{{\rm EM}(R_{\rm max})}{\rm cm^{-6} au} \right)$ & $M_{\rm emit}$ & $f_{\rm emit}$ & $f(R_{\rm max})$ \\
& $(M_{\rm Jup})$ & & (G) & (au) & (K) & (g\,cm$^{-3}$) & & ($M_{\rm Jup}$) & & \\
\hline
$10^{-6}$ & 1  & $-6.04$ & 80 & 0.046 & 1756 & $5.48\times 10^{-8}$ & 19.9 & $1.6\times 10^{-10}$ & $7.8\times 10^{-9}$ & $1.9\times10^{-8}$ \\
$10^{-6}$ & 10 & $-6.95$ & 50 &  0.037 & 1982 & $1.1\times 10^{-7}$ & 21.1 & $1.5\times10^{-10}$ & $2.3 \times10^{-8}$ & $5.5\times10^{-8}$ \\
$10^{-4}$ & 1  & $-5.14$ & 449 & 0.033 & 1789 & $1\times 10^{-8}$ & 21.2 & $2.3\times 10^{-10}$ & $1.1 \times 10^{-7}$ & $4.6\times10^{-8}$ \\
$10^{-4}$ & 10 & $-5.88$ & 172 &  0.033 & 1805 & $1.9\times 10^{-8}$ & 21.1 & $3.2\times10^{-9}$ & $1.9 \times10^{-6}$ & $4.1\times10^{-8}$ \\
\hline
\end{tabular}
\end{table*}

\end{appendix}
\end{document}